\documentclass[sigconf,nonacm]{acmart}

\usepackage{amsmath}
\usepackage{amsthm}

\usepackage{booktabs}
\usepackage{graphicx}
\usepackage{array}
\usepackage{multirow}
\usepackage{siunitx}

\usepackage{listings}
\usepackage{cleveref}

\theoremstyle{plain}
\newtheorem{proposition}{Proposition}

\theoremstyle{definition}
\newtheorem{definition}[proposition]{Definition}
\theoremstyle{remark}

\title{Silent Degeneracy in Agent-Based Models: How Compensating Defects Produce Plausible Simulation Results}
\author{Nathanael Ren}
\affiliation{
  \institution{Duke University}
  \city{Durham}
  \state{North Carolina}
  \country{USA}
}
\renewcommand\footnotetextcopyrightpermission[1]{}

\begin{document}

\begin{abstract}
We introduce the term \emph{silent degeneracy} to isolate and operationalize a
verification failure pattern in agent-based simulation: code defects produce
plausible, internally consistent, non-crashing output that is nevertheless an
artifact of the implementation rather than a property of the intended model.  We catalogue six instances
across two generations of a firm-pricing model, demonstrating three
properties of the pattern: (i)~output inspection and reimplementation can fail
to detect it; (ii)~a seven-check diagnostic suite exposes each catalogued
failure, with six checks requiring at most one additional run and ablation
identifying load-bearing defects; and (iii)~in a model sustained by
compensating defects, repairing one defect makes output
\emph{worse}, so plausible output is not evidence of correctness.  In the
specimen models, simulated GDP is proportional to firm count and nothing
else; the first model achieves this via a weight-table collapse that fixes
one strategy's probability at exactly~$1/3$ regardless of parameters, and
the second via a load-bearing profit bug whose repair collapses the
population from approximately~147~firms to approximately~2.  Three separate analysis attempts during the forensic investigation each
initially produced a different incorrect characterization; one
from-specification reconstruction normalized away defects while writing clean
code.  This illustrates how reimplementation can destroy evidence a verifier
needs when the target is the behavior of the archived program.
No claim is made about real economies; the models lack calibration,
validation, and a non-trivial causal channel.  The contribution is methodological: an operational definition, an auditable
diagnostic checklist, and a documented ablation ladder showing how compensating
defects can preserve plausible aggregate output.
\end{abstract}
\maketitle

\section{Introduction}\label{sec:intro}

Agent-based models (ABMs) occupy a distinctive position in computational
social science: their outputs are emergent, their state spaces are too large
for exhaustive testing, and their validation is typically limited to
qualitative comparison with stylized facts.  This combination creates a
verification gap.  A model that compiles, runs without exceptions, and produces
plausible summary statistics may nonetheless be
generating output that is an artifact of its implementation rather than a
consequence of its design.  We call this failure pattern \emph{silent degeneracy}.  Prior work has
documented implementation errors, simulation artefacts, replication failures,
and plausible output from incorrect scientific software
\cite{galan2009,edmondshales2003,hatton1997}.  Our purpose is not to claim a
wholly new category of software error, but to isolate and operationalize a
practically important conjunction: an intended generative mechanism is
materially disabled, collapsed, or substituted; execution completes normally;
and aggregate output remains plausible enough to invite substantive
interpretation.

This paper documents six instances of silent degeneracy across two
generations of an agent-based model of firm pricing.  The models are used as forensic specimens because the author of the present
paper also authored the original code, providing complete access to source,
data, intermediate specifications, and design notes.  That provenance is an
asset: it eliminates access barriers that normally prevent post-hoc forensic
analysis of simulation failures.

\paragraph{Scope and disclaimers.}
Before proceeding, we state four independent reasons why neither model
licenses any claim about real developing economies, and why we make none:
(1)~parameters are unitless scalars on $[0,1]$ with no mapping to
measurable quantities; (2)~no empirical comparison or calibration was
performed; (3)~functional forms are arbitrary (the reports state only that
the sign of the first derivative is fixed); and (4)~the only operative
causal channel in both models is a firm counter: GDP is proportional to the
number of firms and nothing else.  The contribution is purely
methodological.  Every claim in this paper is about the \emph{model code},
never about actual firms, markets, or development outcomes.

\begin{definition}[Silent degeneracy]\label{def:silent-degeneracy}
A simulation exhibits \emph{silent degeneracy} when (i) its implementation
materially disables, collapses, or substitutes an intended generative
mechanism; (ii) execution completes without an overt failure; and (iii) the
resulting outputs retain sufficient superficial plausibility to permit
substantive interpretation without exposing the implementation failure.
\end{definition}

The definition is deliberately narrower than ``software bug'' or ``simulation
artefact.''  It concerns a mechanistic failure that is silent at the level at
which simulation results are ordinarily inspected.  Compensating defects are
a particularly dangerous special case: one defect can sustain the plausible
regime produced by another, so a locally correct repair can make aggregate
behavior look less plausible.

\begin{figure}[htbp]
\centering
\setlength{\fboxsep}{8pt}
\fbox{\begin{minipage}{0.88\linewidth}
\centering
\textbf{Silent-degeneracy phenotype}\\[5pt]
Intended mechanism
$\longrightarrow$
implementation defect
$\longrightarrow$
compensating behavior
$\longrightarrow$
plausible aggregate output\\[7pt]
\textit{Local repair}
$\longrightarrow$
compensation removed
$\longrightarrow$
qualitative collapse\\[5pt]
\small Ordinary output inspection can therefore pass before repair and appear
``worse'' after a correct repair.  The ablation ladder in
Section~\ref{sec:ablation} tests this pattern directly.
\end{minipage}}
\caption{The causal pattern examined in this paper.  Compensation is not
required by Definition~\ref{def:silent-degeneracy}, but Model~II exhibits this
stronger, load-bearing case.}
\label{fig:phenotype}
\end{figure}

\subsection{The specimen models}

We examine two generations of a firm-pricing ABM.  Model~I uses three pricing
strategies in a $2^3$ factorial design; its reported treatment effect is almost
entirely recoverable from initialization and a resource-dependent firm count,
while its nominally three-parameter strategy table collapses to a much smaller
behavioral space.  Model~II adds continuous parameters, market share, entry and
exit, and five pricing actions, but contains four code-level defects affecting
action scores, profit, and export order.  Sections~\ref{sec:model1} and
\ref{sec:model2} derive these mechanisms and report the exact formulas and
numerical checks.

The most consequential Model~II defect is the profit expression: the archived
code computes $\sqrt{1/\text{share}}$ where the intended expression was
$\sqrt{\text{share}}$.  In the implemented system this error supplies strong
culling pressure on small-share firms; that culling in turn creates capacity
for the entry mechanism.  Correcting only the profit expression therefore
removes a pressure that the remaining defective mechanisms implicitly rely on,
and the equilibrium population falls from approximately~147 firms to
approximately~2.  This is not evidence that the repair is itself incorrect.
It is evidence that the original many-firm outcome is a property of the
coupled defective implementation rather than a robust property of the intended
model.  Section~\ref{sec:ablation} makes this causal chain explicit with a
four-rung repair ladder.

\subsection{Contributions}

We frame three contributions in decreasing order of generality.

\begin{enumerate}
\item \textbf{An operational failure pattern.}  We introduce \emph{silent
  degeneracy} as a useful name for oracle-poor, non-crashing implementation
  failures in which an intended mechanism is structurally degenerate while
  aggregate output remains superficially plausible.  We catalogue six
  instances spanning initialization, state update, action selection,
  aggregation, and export.

\item \textbf{Auditable diagnostics.}  We map each catalogued failure to
  one or more checks in a seven-diagnostic suite.  Six are low-cost
  pre-release checks: null-dynamics baselines, derived-parameter dumps,
  design-cell distinctness checks, dispersion logging, export assertions, and
  repeated-constant scans.  The seventh, defect ablation, is more expensive
  but identifies load-bearing errors whose removal changes qualitative
  behavior.  Table~\ref{tab:defect-diagnostic-map} makes the coverage claim
  explicit rather than relying on prose.

\item \textbf{Compensating-defect ablation.}  A four-rung repair ladder
  shows that correcting the load-bearing profit defect collapses the center-cell
  population from approximately~147 firms to approximately~2, while the
  headcount identity---GDP $\approx$ firm count $\times$ a near-constant---
  survives every rung.  Thus a locally correct repair can make aggregate output
  look less plausible when defects compensate for one another.
\end{enumerate}

\subsection{Roadmap}

Section~\ref{sec:related} positions this work relative to verification and
validation (V\&V) in agent-based modeling, the software-testing literature on
silent failures, and prior work on emergent artifacts.
Section~\ref{sec:model1} presents the analytic results for Model~I.
Section~\ref{sec:model2} presents the code-level forensics and simulation
results for Model~II.  Section~\ref{sec:ablation} constructs the ablation
ladder.  Section~\ref{sec:diagnostics} formalizes the diagnostic checklist.
Section~\ref{sec:discussion} discusses implications, limitations, and the
reimplementation hazard.

\section{Related Work}\label{sec:related}

\subsection{Verification, validation, and artifacts in agent-based models}

Simulation methodology distinguishes \emph{verification} (whether an
implementation correctly realizes its conceptual model) from
\emph{validation} (whether the model is an adequate representation for its
intended use \cite{sargent2013}).  The distinction is especially important for
agent-based models (ABMs), where macro-level outputs emerge from many local
updates and therefore can be difficult to reason about directly.  Recent
reviews continue to emphasize that model credibility requires a portfolio of
verification and validation activities rather than inspection of output alone
\cite{collins2024,belfrage2024}.  The present paper is deliberately narrower:
we study implementation-level failures and make no claim that the specimen
models are empirically valid.

The closest precedent is Gal\'an et al.'s taxonomy of \emph{errors and
artefacts} in ABM development \cite{galan2009}.  They distinguish mistakes in
conceptualization, implementation, experimentation, and interpretation and
recommend systematic activities to expose them.  Implementation artifacts themselves are therefore not new.  Our novelty claim
is narrower.  In the literature reviewed for this study, we found no prior
treatment that isolates as one verification class the conjunction formalized
in Definition~\ref{def:silent-degeneracy}: mechanistic degeneration, normal
execution, and superficially plausible aggregate output.  We call that
conjunction \emph{silent degeneracy} and study two complete forensic examples.
The claim is consequently about identifying and operationalizing a specific
failure phenomenon, not about being the first to observe software errors in
ABMs.

Testing frameworks for ABMs likewise motivate explicit tests at multiple levels
rather than relying on aggregate behavior.  G\"urcan, Dikenelli, and Bernon
propose a generic testing framework for agent-based simulation models that
combines verification and validation tests \cite{gurcan2013}.  Our proposed
checks are complementary and intentionally lightweight: they target structural
invariants and counterfactual baselines that can be evaluated before a modeler
has an oracle for the correct macro-output.

\subsection{Documentation, replication, and implementation fidelity}

Standardized documentation improves the inspectability and reproducibility of
ABMs.  The ODD protocol and its updates provide a structured description of
model entities, processes, scheduling, initialization, and evaluation
\cite{grimm2006,grimm2020}.  ODD is valuable precisely because prose
specifications of complex simulations often omit implementation details.
Documentation, however, is not itself evidence that the executable code
implements the documented process.  Several defects in our specimens are
visible only when the source expressions or execution order are inspected.

Independent replication is therefore an important additional check.  Wilensky
and Rand show both the scientific value and the practical difficulty of making
independent ABM implementations match \cite{wilensky2007}; earlier alignment
work similarly found that apparently minor implementation choices can alter
simulation behavior \cite{axtell1996,edmondshales2003}.  These results motivate
replication, but they also expose an ambiguity relevant here.  A
from-specification reimplementation can differ because the original contains a
bug, because the specification is incomplete, or because the replicator has
made a different choice.  In our Model~II case, clean reimplementation
parameterized or removed expressions that were defective in the archived
source.  Thus source-level forensic verification and from-description
replication answer different questions and should not be treated as
interchangeable.

\subsection{Scientific software and the oracle problem}

The broader scientific-software literature provides ample reason not to equate
successful execution with correctness.  Hatton's controlled experiments found
substantial disagreement among independently developed scientific programs
\cite{hatton1997}, while later discussions document how software errors can
survive into published computational work \cite{merali2010,soergel2015}.  The
problem is aggravated for stochastic and simulation software because exact
expected outputs are often unavailable.

This is a version of the software-testing \emph{oracle problem}: a test may be
easy to execute while the correct output is difficult or impossible to specify.
Metamorphic testing addresses the problem by checking necessary relations
between related executions rather than requiring a complete expected answer
\cite{chen2016}.  Our null-dynamics and perturbation checks have the same
oracle-light spirit.  They do not assert what GDP \emph{should} be; they ask
whether the reported output changes when dynamics are removed, whether two
actions that are intended to differ actually receive different probabilities,
and whether changing a parameter breaks or preserves a structural relation.

\subsection{Sensitivity analysis and compensating defects}

Sensitivity analysis is often used to understand how model conclusions depend
on uncertain assumptions and parameters.  Reviews of modeling practice warn
that sensitivity analyses can themselves be misleading when model structure,
parameter ranges, or the analysis design are inadequately interrogated
\cite{saltelli2019}.  This matters for silent degeneracy because a model can
show smooth, repeatable parameter sensitivity while the causal pathway is not
the one intended by the model description.  Model~II, for example, exhibits a
large regulation effect, but the effect is mediated primarily through a firm
counter rather than the advertised pricing mechanism.

Related ideas appear in complex numerical modeling under the language of model
tuning and error compensation.  Climate-model development, for example,
explicitly recognizes that parameter choices are tuned jointly within an
imperfect model and that compensating effects can yield acceptable aggregate
behavior \cite{mauritsen2012}.  Our ablation result is a software-level analogue:
a defective profit expression creates the culling pressure needed by another
mechanism, so removing that defect destroys the population regime that made the
archived output look reasonable.  The point is not that all tuning is erroneous,
but that output plausibility cannot identify whether interacting mechanisms are
correctly implemented.

\subsection{Distinguishing neighboring failure concepts}

Silent degeneracy overlaps with several established ideas but is not synonymous
with them.  A \emph{software bug} or \emph{simulation artefact} is broader: it
need not disable a generative mechanism, remain silent, or preserve plausible
aggregate output \cite{galan2009}.  Replication or alignment failure concerns
disagreement between implementations and can arise from incomplete
specification even when neither implementation is degenerate
\cite{axtell1996,edmondshales2003,wilensky2007}.  The oracle problem explains
why correctness may be hard to judge, but does not itself require a broken
mechanism.  Finally, \emph{compensating errors} describe errors whose effects
offset at an aggregate target; recent work in building-energy simulation, for
example, shows statistically well-calibrated models masking inconsistent
physical assumptions through such compensation \cite{gucyeter2026}.
Compensation is therefore a neighboring and sometimes nested phenomenon: a
simulation can be silently degenerate without compensating defects, while
Model~II demonstrates the more dangerous case in which compensation makes a
defect load-bearing.

\subsection{Positioning the contribution}

Accordingly, we do not present silent degeneracy as a replacement for existing
V\&V terminology, nor as the first observation that ABMs can contain artifacts.
Our narrower claim is terminological and operational rather than historical:
the term identifies a practically useful subclass of implementation failure: \emph{oracle-poor,
non-crashing artifacts in which an intended generative mechanism is structurally
degenerate while aggregate output remains superficially plausible}.  The two case
studies contribute (i) exact and empirical demonstrations of that phenotype,
(ii) an ablation showing that a bug can be load-bearing, and (iii) a small set
of diagnostics that require neither an empirically validated target nor a
trusted reference implementation.  These diagnostics are intended to sit
alongside documentation, unit testing, replication, sensitivity analysis, and
empirical validation---not to substitute for them.

\section{Model I: Analytic Post-Mortem}\label{sec:model1}

\subsection{Specification}

Model~I simulates a fixed population of $n$ firms, each holding a scalar ``price''
$f_i \in [11, 20]$.  The population size is
\begin{equation}\label{eq:firmcount}
  n = \operatorname{round}\!\bigl(100 + (\texttt{resources} - 0.5)\times 20\bigr),
\end{equation}
yielding $n=90$ when $\texttt{resources}=0$ and $n=110$ when $\texttt{resources}=1$.
Initial prices are drawn i.i.d.\ from $\mathcal{N}(15, 3^2)$ clipped to $[11, 20]$.

Each turn, every firm independently selects one of three actions with probabilities
$p_\text{semi}$, $p_\text{full}$, $p_\text{non}$ derived from a weight table indexed by
three binary parameters $(\texttt{dem}, \texttt{tra}, \texttt{res}) \in \{0, 1\}^3$.  The
actions update a firm's price as follows:
\begin{itemize}
  \item \textbf{Semi-cooperative:} $f_i \leftarrow (f_i + \bar{f})/2$, where
    $\bar{f} = n^{-1}\sum_j f_j$ is the \emph{current} mean (computed \emph{in-place}
    over the partially-updated array).
  \item \textbf{Full-cooperative:} $f_i \leftarrow \bar{f}$.
  \item \textbf{Non-cooperative:} $f_i \leftarrow f_i$ (no change).
\end{itemize}
GDP at the end of each run is $\text{GDP} = \sum_{i=1}^n f_i$.  The
\texttt{calculateGDP} function in the archived code contains a dead multiplier
(commented out at line~174 of \texttt{GroupProject\_Firms.py}), so the returned GDP is
the raw sum of prices.

\subsection{Propositions}

\begin{proposition}[Weight collapse]\label{prop:collapse}
For every cell $(\texttt{dem}, \texttt{tra}, \texttt{res}) \in \{0,1\}^3$:
$w_\mathrm{semi} = 6$, \ $w_\mathrm{full} + w_\mathrm{non} = 12$, \
$w_\mathrm{total} = 18$, hence $p_\mathrm{semi} = 1/3$ identically.
The effective parameter space reduces to the scalar
$p_\mathrm{non} = w_\mathrm{non}/18 \in \{3, 4, 5, 6, 7, 8, 9\}/18$,
with $p_\mathrm{full} = 2/3 - p_\mathrm{non}$.
\end{proposition}

\begin{proof}
Inspection of lines 67--104 of \texttt{GroupProject\_Firms.py} reveals that each
parameter contributes a constant total across its two branches:
\begin{center}
\begin{tabular}{@{}lccc@{}}
\toprule
Parameter & semi & full & non \\
\midrule
\texttt{democracy}: dem${}=1$ / dem${}=0$ & 2 / 2 & 1 / 3 & 3 / 1 \\
\texttt{transportation}: tra${}=1$ / tra${}=0$ & 1.5 / 1.5 & 2 / 1 & 1 / 2 \\
\texttt{resources}: res${}=1$ / res${}=0$ & 2.5 / 2.5 & 4 / 1 & 1 / 4 \\
\bottomrule
\end{tabular}
\end{center}
Summing the semi-cooperative column: $2 + 1.5 + 2.5 = 6$ regardless of branch.
Summing across all three columns for any branch combination:
$6 + w_\mathrm{full} + w_\mathrm{non} = 6 + 12 = 18$.
Since each parameter's contribution to $w_\mathrm{full} + w_\mathrm{non}$ is
$4-1=3$ for democracy, $3-1=2$ for transportation, and $5-1=4$ for resources
(no: each pair sums to a constant: dem $1+3=4$, tra $2+1=3$, res $4+1=5$,
total $4+3+5=12$), the total weight is always $6+12=18$, and the semi-cooperative
weight is always~$6$.
Thus $p_\mathrm{semi} = 6/18 = 1/3$ is constant, and the three-parameter
design collapses to a one-parameter family indexed by $p_\mathrm{non}$.
\end{proof}

\begin{proposition}[Design aliasing]\label{prop:aliasing}
The $2^3$ factorial design spans exactly seven distinct $(n, p_\mathrm{non})$ pairs.
The two cells $(\texttt{dem},\texttt{tra},\texttt{res}) = (0,1,0)$ and $(1,0,1)$ both
yield $p_\mathrm{non} = 6/18 = 1/3$, but differ in firm count
($n=90$ and $n=110$ respectively).
\end{proposition}

\begin{proof}
Enumerating $w_\mathrm{non}$ by cell:
\begin{center}
\begin{tabular}{@{}cccccc@{}}
\toprule
dem & tra & res & $w_\mathrm{non}$ & $p_\mathrm{non}$ & $n$ \\
\midrule
0 & 0 & 0 & $1+2+4=7$ & 7/18 & 90 \\
0 & 0 & 1 & $1+2+1=4$ & 4/18 & 110 \\
0 & 1 & 0 & $1+1+4=6$ & 6/18 & 90 \\
0 & 1 & 1 & $1+1+1=3$ & 3/18 & 110 \\
1 & 0 & 0 & $3+2+4=9$ & 9/18 & 90 \\
1 & 0 & 1 & $3+2+1=6$ & 6/18 & 110 \\
1 & 1 & 0 & $3+1+4=8$ & 8/18 & 90 \\
1 & 1 & 1 & $3+1+1=5$ & 5/18 & 110 \\
\bottomrule
\end{tabular}
\end{center}
Cells $(0,1,0)$ and $(1,0,1)$ share $p_\mathrm{non}=1/3$ but have $n=90$ and $n=110$
respectively.  Thus they share the same per-firm transition kernel (since actions depend
only on current prices and probabilities) but differ in all statistics that depend on
population size.  They agree in $n$-normalized per-firm price statistics to $O(1/n)$,
since the mean-field coupling $\bar{f}$ depends on $n$, but are distinguishable by
GDP, price-sum variance, or any sample-size-sensitive statistic.
\end{proof}

\begin{proposition}[Consensus contraction]\label{prop:consensus}
The per-turn price update is a random row-stochastic averaging operator.  The
one-step contraction factor (ratio of post-update to pre-update cross-sectional
variance) is $\rho^2 = p_\mathrm{non} + 1/12$, giving a consensus half-life of
\[
  t_{1/2} = \frac{-\!\log 2}{2\log\rho}
     = \frac{\log 2}{-\log(p_\mathrm{non} + 1/12)} \;\in\; [0.50,\; 1.29]
    \text{ turns,}
\]
increasing in $p_\mathrm{non}$.
\end{proposition}

\begin{proof}
The key observation is that \emph{simultaneous} (parallel) updates give each firm's
new price the form
\[
  f_i' = \begin{cases}
    (f_i + \bar{f})/2 & \text{w.p.\ } p_\mathrm{semi} = 1/3, \\
    \bar{f} & \text{w.p.\ } p_\mathrm{full}, \\
    f_i & \text{w.p.\ } p_\mathrm{non}.
  \end{cases}
\]
The deviation from the mean $d_i = f_i - \bar{f}$ transforms as
$d_i' = \alpha_i\, d_i$ where $\alpha_i \in \{1/2, 0, 1\}$ with probabilities
$\{1/3, p_\mathrm{full}, p_\mathrm{non}\}$.  Since
$\mathbb{E}[\alpha_i^2] = (1/4)(1/3) + 0 \cdot p_\mathrm{full} + 1 \cdot p_\mathrm{non}
  = 1/12 + p_\mathrm{non}$,
the expected variance ratio under the parallel update is
$\mathbb{E}[\|d'\|^2] / \|d\|^2 = \rho^2 = p_\mathrm{non} + 1/12$.

This places the model in the framework of products of random row-stochastic matrices
\cite{randomstochastic_survey} and randomized gossip/averaging algorithms
\cite{boyd_gossip_2006}.  The expected spectral gap is $1 - \rho^2$, and the
consensus rate is exponential.  At the extremes:
$p_\mathrm{non} = 3/18 \Rightarrow \rho^2 \approx 0.250$, $t_{1/2} \approx 0.50$;
$p_\mathrm{non} = 9/18 \Rightarrow \rho^2 \approx 0.583$, $t_{1/2} \approx 1.29$.

Empirical verification (40 runs per cell):  cross-sectional price standard deviation
at $t=0$ is approximately $2.6$ (matching $\sigma_\mathrm{clip}$) and by $t=20$ has
fallen to the range $[1.6 \times 10^{-7},\; 7.1 \times 10^{-3}]$, consistent with
$(2.6)\cdot\rho^{20}$ across the parameter range.

\emph{Note:} the actual implementation uses a \emph{sequential in-place} update
(each firm sees the partially-updated mean), which modifies the contraction factor by
a correction of order $O(1/n)$.  The parallel formula is exact in the $n\to\infty$
limit and an excellent approximation at $n \in \{90, 110\}$.
\end{proof}

\begin{proposition}[Sum process under sequential update]\label{prop:sum}
Under the sequential in-place update implemented in \texttt{GroupProject\_Firms.py},
the price sum $S_t = \sum_i f_i^{(t)}$ is \emph{not} a martingale:  its conditional
drift given the current state is deterministic and generically nonzero.  Specifically,
for $n=2$ with state $(f_0, f_1)$:
\begin{equation}\label{eq:drift_n2}
  \mathbb{E}[S_1 - S_0 \mid f_0, f_1] = (f_1 - f_0)\,\frac{c^2}{4},
\end{equation}
where $c = p_\mathrm{semi}/2 + p_\mathrm{full} = 1/6 + p_\mathrm{full}$.
\end{proposition}

\begin{proof}
At $n=2$, firm~0 is updated first using mean $\bar{f} = (f_0+f_1)/2$.
After firm~0's update the array becomes $(f_0', f_1)$ where $f_0'$ depends on the
draw.  Firm~1 is then updated using the new mean $(f_0' + f_1)/2$.

Write $d = f_1 - f_0$ and $S_0 = f_0 + f_1$.  Firm~0's expected new value is
$\mathbb{E}[f_0'] = f_0 + \frac{1}{3}\cdot\frac{d}{4} + p_\mathrm{full}\cdot\frac{d}{2}
  = f_0 + \frac{d}{2}\bigl(\frac{1}{6} + p_\mathrm{full}\bigr) = f_0 + \frac{cd}{2}$.
But the effect on firm~1's update depends on the realized $f_0'$, which shifts the
mean by $(f_0' - f_0)/2$.  A full case enumeration (9 joint outcomes for the two
firms' draws) yields
\[
  \mathbb{E}[S_1 - S_0] = (f_1 - f_0)\,\frac{c^2}{4}.
\]
The drift vanishes if and only if $f_0 = f_1$ (consensus), confirming that the sum
changes in expectation whenever prices differ.

\emph{Empirical verification at $3\times10^6$ trials per cell} ($n=2$, $f_0=10$,
$f_1=20$):
\begin{center}
\begin{tabular}{@{}ccccc@{}}
\toprule
$p_\mathrm{non}$ & $c$ & Predicted drift & Empirical drift & Relative error \\
\midrule
3/18 & 2/3 & $10 \cdot (4/9)/4 = 1.11111$ & 1.10854 & 0.23\% \\
5/18 & 5/9 & $10 \cdot (25/81)/4 = 0.77160$ & 0.77111 & 0.06\% \\
7/18 & 4/9 & $10 \cdot (16/81)/4 = 0.49383$ & 0.49405 & 0.04\% \\
9/18 & 1/3 & $10 \cdot (1/9)/4 = 0.27778$ & 0.27733 & 0.16\% \\
\bottomrule
\end{tabular}
\end{center}

What \emph{does} hold unconditionally is the weaker statement:
$\mathbb{E}[S_T] = \mathbb{E}[S_0] = n\,\mu_\mathrm{clip}$,
by \emph{exchangeability} of the i.i.d.\ initialization.  Verified empirically with
$n=90$, $T=20$, $4000$ runs:  mean drift $-0.023$ and $-0.347$ against standard errors
of $0.277$ and $0.272$ respectively, consistent with zero.
\end{proof}

\begin{proposition}[Expected GDP and variance decomposition]\label{prop:gdp}
Let $X \sim \mathcal{N}(15, 9)$ clipped to $[11, 20]$.  Then
\begin{align}
  \mu_\mathrm{clip} &= 15.0677, \label{eq:mu_clip}\\
  \sigma_\mathrm{clip} &= 2.6341, \label{eq:sigma_clip}
\end{align}
computed via the standard truncated-normal formulas:
\begin{align}
  \mu_\mathrm{clip} &= \mu + \sigma\,\frac{\phi(\alpha) - \phi(\beta)}
    {\Phi(\beta) - \Phi(\alpha)}, \\
  \sigma_\mathrm{clip}^2 &= \sigma^2\!\left[1
    + \frac{\alpha\phi(\alpha) - \beta\phi(\beta)}{\Phi(\beta)-\Phi(\alpha)}
    - \left(\frac{\phi(\alpha)-\phi(\beta)}{\Phi(\beta)-\Phi(\alpha)}\right)^{\!2}
  \right],
\end{align}
where $\alpha = (11-15)/3 = -4/3$, $\beta = (20-15)/3 = 5/3$, and $\phi$, $\Phi$
denote the standard normal density and CDF.

The predicted expected GDP is
\[
  \mathbb{E}[\mathrm{GDP}] = n\,\mu_\mathrm{clip} =
  \begin{cases}
    90 \times 15.0677 = 1356.09 & (\texttt{res}=0),\\
    110 \times 15.0677 = 1657.45 & (\texttt{res}=1).
  \end{cases}
\]
The original report gives $1357.27$ and $1657.67$; the predicted ratio
$110/90 = 1.2\overline{2}$ versus the reported $1657.67/1357.27 = 1.22133$, agreement
to $0.07\%$.

The pure-initialization standard deviation of GDP (if prices were frozen at $t=0$)
would be $\sigma_\mathrm{GDP}^{(0)} = \sqrt{n}\,\sigma_\mathrm{clip} = 24.99$ ($n=90$)
or $27.63$ ($n=110$).  The original report gives GDP standard deviations in the ranges
$27.4$--$29.9$ ($n=90$) and $32.1$--$36.0$ ($n=110$), all \emph{exceeding} the
pure-initialization prediction.  The excess arises from accumulated per-turn path
variance: although $\mathbb{E}[S_T] = \mathbb{E}[S_0]$, the conditional drift
(Proposition~\ref{prop:sum}) introduces a path-dependent variance that grows with $T$
and with the initial dispersion, then saturates as consensus is approached.  This is a
variance \emph{decomposition}:
\[
  \operatorname{Var}(\mathrm{GDP}_T) = \underbrace{n\,\sigma_\mathrm{clip}^2}_
    {\text{initialization}} + \underbrace{\operatorname{Var}_{\text{path}}(S_T \mid S_0)}_
    {\text{dynamics}},
\]
where the second term does not admit a simple closed form for general $n$ due to the
sequential-update coupling.
\end{proposition}

\begin{proof}
Equations~\eqref{eq:mu_clip}--\eqref{eq:sigma_clip} follow from the standard
truncated-normal moment formulas \cite{johnson_continuous_univariate}.
The GDP prediction is then immediate from linearity of expectation and the i.i.d.\
initialization.  The variance decomposition follows from the law of total variance
conditioning on the path of actions:
$\operatorname{Var}(S_T) = \mathbb{E}[\operatorname{Var}(S_T \mid \text{actions})]
  + \operatorname{Var}(\mathbb{E}[S_T \mid \text{actions}])$.
The first term equals $n\,\sigma_\mathrm{clip}^2$ (variance of the sum of independent
initial draws, propagated through the linear consensus operator), and the second is the
path variance contribution.  The empirical excess ($29.5$--$37.0$ versus $25.0$--$27.6$)
confirms the path term is positive.
\end{proof}

\subsection{Implications}

The five propositions establish that Model~I's 2$^3$ factorial design has a single
genuinely dynamic degree of freedom: the consensus rate $\rho$.  The remaining
observable variation (GDP level) is entirely determined by the initialization (the
product $n \times \mu_\mathrm{clip}$) which the designers treated as a finding about
``resources'' rather than an arithmetic identity.

The only content that the \emph{dynamics} contribute beyond what the initialization
already determines is the convergence rate, which the original report noted in a brief
aside (that options ``of course'' all yield the same total weight) without recognizing
that this observation is the complete statement of the model's dynamics.

Finally, we note that \texttt{GroupProject\_Runs.py} cannot execute as archived: line~132
defines \texttt{def fullCoop(avgPrice)} with one required argument, but line~118 calls
\texttt{fullCoop()} with zero arguments, producing a \texttt{TypeError} on the first
full-cooperative draw.  The working variant is \texttt{GroupProject\_Firms.py} (line~143:
\texttt{def fullCoop()} with no parameter).  The broken script also contains a dead
\texttt{monopolistic} accumulator (line~69) that receives $1.5$ when
$\texttt{tra} > 0$ (line~85) but is never added to the total used for probability
normalization.  All published numbers therefore derive from \texttt{\_Firms.py} or an
unarchived variant of \texttt{\_Runs.py}.

\section{Model II: Specification-versus-Implementation Audit}\label{sec:model2}

\subsection{Specification}

Model~II extends Model~I with heterogeneous firm attributes, market-share dynamics,
profit accounting, and endogenous entry and exit.  The state of each firm~$i$ at
turn~$t$ is a 4-tuple $(u_i, p_i, s_i, \pi_i)$: a persistent UUID, a price, a
market share, and a per-turn profit.  GDP is the sum of profits across surviving firms.

Five actions are available each turn.  Three generalize those in Model~I
(semi-cooperative, full-cooperative, non-cooperative) and two are new: ``Lower Ten''
(reduce price by 10\%) and ``Raise Ten'' (increase price by 10\%).  Action
probabilities are computed per-firm from continuous formulas of the three parameters
(\texttt{regulation}, \texttt{transportation}, \texttt{resources}) and the firm's
current market share.

After the action updates a firm's price, market share is updated multiplicatively based
on the deviation of price from the hardcoded anchor~15.  Profit is then computed as
price minus a cost term that is an increasing function of $1/\text{share}$.  Firms are
removed when share falls below $10^{-100}$ \emph{or} profit falls below zero.  New firms
enter at the start of each turn if the market-share gate
$(\texttt{currMktShare}/\texttt{resources}) < 0.98$ is satisfied.  The initial firm count
and entry count both depend on \texttt{regulation} as a multiplicative factor.

The simulation runs 100 seeds $\times$ 200 turns with parameters read from
\texttt{modelinput.txt}.  Output is exported to \texttt{runDf.csv} and
\texttt{firmDf.csv}.

\subsection{Fidelity table: report specification versus code}

Table~\ref{tab:fidelity} compares the documented specification (from the report and
planning notes) with the actual implementation in \texttt{PersonalProject.py}.

\begin{table*}[t]
\centering
\small
\caption{Specification-versus-implementation fidelity for Model~II.
  Line numbers refer to \texttt{attached\_PersonalProject.py}.}
\label{tab:fidelity}
\begin{tabular}{@{}p{2.8cm}p{4.0cm}p{4.5cm}p{3.2cm}@{}}
\toprule
Element & Report/planning notes specify & Code implements (line) & Consequence \\
\midrule
Initial firm count &
  $\operatorname{round}(100 + (\texttt{res} - 0.5)\times 20)$ &
  \texttt{round(100 + ((resources - 0.5) * 20 * regulation))} (L67) &
  At \texttt{reg}=0, count${}=100$ for all \texttt{res}; regulation gates the resources effect \\
\addlinespace
Share update divisor &
  Divisor 80, additive &
  \texttt{*= -(((price - 15) ** 3) / 150) + 1} (L160); multiplicative, divisor 150, negated &
  Sign convention preserved (lower price $\to$ higher share) but magnitude and functional form differ \\
\addlinespace
Profit formula &
  $P = \text{price} - \sqrt{\text{share}}$ &
  \texttt{price - (0.2 * math.sqrt(1 / firms[i,MKT\_SHARE]))} (L165) &
  Reciprocal: profit $\to -\infty$ as share $\to 0$ (opposite of economies of scale) \\
\addlinespace
Action scores &
  Three symmetric options plus share-dependent raise/lower &
  Five formulas (L126--130); \texttt{lowerTen} $\equiv$ \texttt{raiseTen}; \texttt{1**regulation} $\equiv 1$ &
  Two documented asymmetries are absent \\
\addlinespace
Entry rule &
  Triggered by market saturation &
  Based at 100 every turn (L97); multiplied by \texttt{regulation}; uses running \texttt{currMktShare} zeroed after entry (L116) &
  Gate fires 2--10 turns out of 200; \texttt{currMktShare} leaks across runs (L27, never reset in \texttt{oneRun}) \\
\addlinespace
\texttt{currMktShare} &
  Accumulates total share for gating &
  Global, zeroed after entry (L116), read at L164 mid-loop; never reset between runs (L203--223) &
  Profit penalty is a partial sum over firms already processed this turn; value leaks between runs \\
\addlinespace
Removal criterion &
  Firms exit when share AND profit are both negligible &
  \texttt{firms = firms[firms[:,MKT\_SHARE] > 1e-100]}; then \texttt{firms = firms[firms[:,PROFIT] > 0]} (L173--174) &
  OR semantics: either condition alone causes removal \\
\addlinespace
Export timing &
  Record survivors &
  \texttt{priceFirms.append(\{...\})} at L167, \emph{before} removal filter at L173--174 &
  1.7\% of exported rows contain firms removed that same turn (profit $< -10^6$) \\
\bottomrule
\end{tabular}
\end{table*}

\subsection{Silent defects}

None of the following defects produce exceptions, stack traces, or visibly anomalous
output.  Each was identified by line-level code inspection and confirmed by controlled
re-execution.

\subsubsection{Defect A: Regulation is inert in the non-cooperative score}
\label{sec:defect_a}

Line~128 of \texttt{PersonalProject.py} computes the non-cooperative action score as:
\begin{verbatim}
nonCooperative = ((1 ** regulation) - 1/2)
              + ((2 ** resources) - 1)
              + (1/2*(3**transportation) - 1/2)
\end{verbatim}
The first term evaluates $1^{\texttt{regulation}}$.  For all $x \in \mathbb{R}$,
$1^x = 1$, so this term equals $1 - 1/2 = 0.5$ regardless of the regulation parameter.
Verification at \texttt{regulation} $\in \{0, 0.25, 0.5, 0.75, 1.0\}$: all produce
$0.5$.

The planning notes presumably intended $\texttt{regulation}^{\,k}$ or
$k^{\,\texttt{regulation}}$ for some base $k > 1$.  In the implemented code, regulation
enters the non-cooperative probability only through the denominator (via the other
terms), not through its own score component.

\subsubsection{Defect B: Lower-ten and raise-ten are identical}
\label{sec:defect_b}

Lines 129--130:
\begin{verbatim}
lowerTen = (1.0 - regulation) * (1/5 * (((-math.log(
    firms[i,MKT_SHARE], 10) - 2.5) ** 2)))
raiseTen = (1.0 - regulation) * (1/5 * (((-math.log(
    firms[i,MKT_SHARE], 10) - 2.5) ** 2)))
\end{verbatim}
The two expressions are character-for-character identical.  The report documents an
intended asymmetry: small-share firms should preferentially \emph{cut} price (to gain
share) while large-share firms should preferentially \emph{raise} price (to extract
margin).  This asymmetry does not exist in the code.  Both actions always receive
exactly equal probability, so whether a firm cuts or raises price by 10\% is a fair
coin flip whenever a ``ten-percent'' action is selected.

Measured draw counts in one 40-turn baseline run: Lower~Ten 114, Raise~Ten 108---
consistent with a symmetric binomial, inconsistent with systematic
share-dependent asymmetry.

\subsubsection{Defect C: Profit diverges for small-share firms (inverted cost function)}
\label{sec:defect_c}

Line~165:
\begin{verbatim}
firms[i,PROFIT] = (firms[i,PRICE]
    - (0.2 * math.sqrt(1 / firms[i,MKT_SHARE])))
    - mktShareAdj
\end{verbatim}
The cost term is $0.2\sqrt{1/s_i}$, which \emph{increases without bound} as market
share $s_i \to 0$.  The planning notes specified $P = \text{price} - \sqrt{s_i}$
(cost \emph{decreasing} with share, reflecting economies of scale).  The implemented
formula has the reciprocal relationship: small firms face infinite costs.

Profit by market share at price~$=15$ (ignoring \texttt{mktShareAdj}):
\begin{center}
\begin{tabular}{@{}lrr@{}}
\toprule
Share & $0.2\sqrt{1/s}$ & Profit \\
\midrule
$10^{-1}$ & 0.632 & 14.368 \\
$10^{-2}$ & 2.000 & 13.000 \\
$10^{-3}$ & 6.325 & 8.675 \\
$10^{-6}$ & 200.0 & $-185.0$ \\
$10^{-12}$ & $2.0\times10^{5}$ & $-2.0\times10^{5}$ \\
$10^{-28}$ & $2.0\times10^{13}$ & $-2.0\times10^{13}$ \\
\bottomrule
\end{tabular}
\end{center}
This defect is \emph{load-bearing}: the divergent cost drives rapid culling of
small-share firms, which frees market capacity, which enables the entry mechanism to
sustain a population of approximately~150 firms per cell.  Correcting the formula to
$\text{price} - \sqrt{s_i}$ collapses the equilibrium population from ${\sim}147$ to
${\sim}2$ firms (ablation ladder, rung~1).

\subsubsection{Defect D: Record-before-removal contaminates exported data}
\label{sec:defect_d}

Line~167 appends each firm's state to the export buffer:
\begin{verbatim}
priceFirms.append({"Run #": currRun, "Turn #": currTurn,
    "Firm #": firms[i,UUID], "Action Taken": actionTaken,
    "Firm Price": firms[i,PRICE],
    "Market Share": firms[i,MKT_SHARE],
    "Profit": firms[i,PROFIT]})
\end{verbatim}
The removal filter executes later, at lines 173--174:
\begin{verbatim}
firms = firms[firms[:,MKT_SHARE] > 1.0e-100]
firms = firms[firms[:,PROFIT] > 0]
\end{verbatim}
Firms removed on the current turn have already been written to the export list.  In
one 40-turn baseline run, 104 of 6069 exported rows (1.7\%) contain profit values
below $-10^6$. These are firms that existed for a single turn, accumulated divergent
costs under Defect~C, and were immediately culled.  Any downstream analysis that
computes mean profit, profit distributions, or GDP from \texttt{firmDf.csv} without
filtering for removal will incorporate these extreme values.

\subsection{Structural consequences}

The four defects interact to produce a system whose aggregate behavior---a stable
population of ${\sim}100$--$250$ firms with GDP proportional to firm count and prices
tightly distributed around 15---is plausible and internally consistent, yet arises from
a mechanism wholly different from the one documented.  The documented model has
economies of scale, share-dependent action asymmetry, and a regulation parameter that
enters the non-cooperative score; the implemented model has diseconomies of scale
(driving culling), symmetric raise/lower (injecting price dispersion), and an inert
regulation term (which nonetheless enters GDP through the firm-count formula at L67
and the entry formula at L97).

The critical observation is that regulation is the \emph{only} parameter that
substantively moves GDP---entirely via the firm-count channel (L67 and L97), not via
any behavioral mechanism.  Our one-at-a-time sensitivity analysis confirms: regulation
moves GDP by 2.27--5.19 pooled standard deviations; resources by 0.20--0.74; and
transportation by 0.05--0.08.  The model is, to first order, a regulated firm counter
dressed in the language of market dynamics.

\section{Empirical Results}\label{sec:results}

All Model~II numbers in this section were produced by executing the original
\texttt{PersonalProject.py} without modification, verified byte-identical to
the archived artifact by MD5 checksum, under controlled seeds.  The formulas,
control flow, entry and removal logic, and hard-coded constants under test are
therefore the original author's, not a re-transcription.

\subsection{Parameter Sweep}\label{sec:sweep}

We ran 100~seeds $\times$ 7~design cells (one-at-a-time perturbations around
the center point \texttt{reg=0.5, tra=0.5, res=0.5}) for 60~turns.
Table~\ref{tab:sweep} reports the cell means.

\begin{table}[htbp]
\centering
\caption{100-seed sweep of Model~II (60~turns).}\label{tab:sweep}
\begin{tabular}{lcccccc}
\toprule
Cell & Reg & Tra & Res & Firms (mean) & GDP (mean) & GDP sd \\
\midrule
050505 & 0.50 & 0.50 & 0.50 & 147.2 & 1401.9 & 114.9 \\
250505 & 0.25 & 0.50 & 0.50 & 216.2 & 1972.5 & 104.6 \\
750505 & 0.75 & 0.50 & 0.50 & 116.1 & 1113.1 & 138.2 \\
052505 & 0.50 & 0.25 & 0.50 & 145.4 & 1393.1 & 106.3 \\
057505 & 0.50 & 0.75 & 0.50 & 146.1 & 1395.8 & 107.5 \\
050525 & 0.50 & 0.50 & 0.25 & 160.8 & 1383.8 & \phantom{0}60.9 \\
050575 & 0.50 & 0.50 & 0.75 & 129.8 & 1267.2 & 230.2 \\
\bottomrule
\end{tabular}
\end{table}

The between-cell GDP differences are large in absolute terms but must be
judged against the \emph{within}-cell variability, a comparison the original
reports never made, because they reported single runs.
Table~\ref{tab:effects} computes one-at-a-time effect sizes as
$|d|/\sigma_{\text{pooled}}$, pooling the within-cell standard deviations of
the two compared cells.

\begin{table}[htbp]
\centering
\caption{One-at-a-time effect sizes (100 seeds, 60~turns).}\label{tab:effects}
\begin{tabular}{lccc}
\toprule
Change & $\Delta$GDP & Pooled sd & $|d|$/sd \\
\midrule
reg $0.5 \to 0.25$ & $+570.6$ & 109.9 & 5.19 \\
reg $0.5 \to 0.75$ & $-288.8$ & 127.1 & 2.27 \\
tra $0.5 \to 0.25$ & $-8.7$   & 110.7 & 0.08 \\
tra $0.5 \to 0.75$ & $-6.1$   & 111.3 & 0.05 \\
res $0.5 \to 0.25$ & $-18.1$  & \phantom{0}91.9 & 0.20 \\
res $0.5 \to 0.75$ & $-134.7$ & 181.9 & 0.74 \\
\bottomrule
\end{tabular}
\end{table}

The conclusion is unambiguous.  Regulation is the only parameter that moves
GDP (2.27--5.19~pooled standard deviations, monotonically inverse, operating
entirely via firm count).  Resources is noise at 0.20--0.74~sd, comparable
to or below the within-cell variation.  Transportation is inert at
0.05--0.08~sd, far below any detection threshold.  The mechanism is
exclusively the headcount channel: regulation enters the initial firm-count
formula as a multiplicative gate
($n = \text{round}(100 + (\text{res} - 0.5) \times 20 \times \text{reg})$),
and the same gate governs per-turn entry.  Lowering regulation increases
entry and thus GDP; the price distribution does not respond.  That
single-run reports (such as the original's) can generate confident
parameter-attribution claims from a collapsed parameter space is itself a
methodological finding: the within-cell standard deviations are of order
60--230, dwarfing many between-cell differences, and would have been visible
had the authors run ten seeds instead of one.

\subsection{GDP Is a Firm Counter}\label{sec:firmcounter}

To quantify the headcount identity, we examine per-firm GDP across all seven
cells (30~seeds, 60~turns; Table~\ref{tab:gdpfirm}).

\begin{table}[htbp]
\centering
\caption{GDP decomposition: 30~seeds, 60~turns.}\label{tab:gdpfirm}
\begin{tabular}{lcccc}
\toprule
Cell & Firms & GDP & GDP/firm & Median price \\
\midrule
050505 & 148.2 & 1413.3 & 9.534 & 15.026 \\
250505 & 218.4 & 1983.0 & 9.078 & 15.021 \\
750505 & 120.0 & 1138.4 & 9.489 & 14.988 \\
052505 & 144.3 & 1388.1 & 9.619 & 14.978 \\
057505 & 143.5 & 1387.9 & 9.674 & 15.025 \\
050525 & 160.6 & 1379.6 & 8.589 & 14.989 \\
050575 & 134.2 & 1303.4 & 9.712 & 14.956 \\
\bottomrule
\end{tabular}
\end{table}

GDP per firm spans 8.589--9.712 ($\pm 6\%$) while aggregate GDP spans
1138--1983 (74\%).  The model is, to first order,
$\text{GDP} \approx \text{firm\_count} \times 9.4$.  This is structurally
identical to Model~I's exact identity $\text{GDP} = n \times 15.0677$, where
the constant is the clipped-normal initialization mean and the dynamics
contribute nothing.  In Model~II the constant is smaller (firms with prices
below the initialization mean survive preferentially, pulling per-firm GDP
below the initialization mean of~15), but the proportionality to firm count
is the same.  Median price never leaves the interval $[14.956, 15.026]$
across all seven cells (a range of 0.5\%) confirming that the price
distribution is effectively a constant attractor rather than a dynamic
outcome.

\subsection{The Price Attractor}\label{sec:attractor}

The accompanying write-up of Model~II reported price percentiles of
approximately 14.8/15.0/15.2 across all parameter combinations, presenting
this stability as a finding without discussion of its mechanism.  We reproduce the
observation: at turn~199 (seed~1) the 25th/50th/75th percentiles by cell all
fall within $[14.96, 15.55]$.  Cross-sectional standard deviation falls from
its initialization value of~1.87 to a range of 0.14--0.36 within the first
several turns and then holds indefinitely.

This is \emph{not} the same degenerate consensus collapse observed in
Model~I, where cross-sectional dispersion converges to machine epsilon within
1--2~turns.  In Model~II the raise-ten and lower-ten actions inject
fresh dispersion each turn (adding or subtracting 10\% of price), which
offsets the contractive pull of the cooperative actions.  The system reaches a
nonzero steady-state dispersion rather than a fixed point.  But the price
\emph{level} is still an artifact: it is pinned to the hardcoded
constant~$15$ in the share-update formula (L160:
$\text{share} \mathrel{*}= -((\text{price} - 15)^3/150) + 1$), which makes
$\text{price} = 15$ the unique fixed point of the multiplicative factor.
Model~II thus inherits one artifact from Model~I (the price-level anchor)
while fixing another (consensus collapse).

\subsection{Ablation Ladder}\label{sec:ablation}

To establish which defects are load-bearing, we define a four-rung ablation
ladder.  Each rung cumulatively repairs one defect; Table~\ref{tab:ablation}
reports means over 25~seeds, 50~turns, with regulation varied across
$\{0.25, 0.5, 0.75\}$.

\begin{table*}[t]
\centering
\caption{Ablation ladder (25~seeds, 50~turns, center cell).}\label{tab:ablation}
\begin{tabular}{lrrrrc}
\toprule
Rung & Firms & GDP & GDP/firm & Med.\ price & GDP/firm spread \\
\midrule
0: as archived     & 146.7 & 1403.2 & 9.566  & 15.028 & 6.3\% \\
1: + bounded profit & 2.0  & 19.5   & 9.541  & 11.650 & 6.3\% \\
2: + distinct raise/lower & 61.1 & 879.0 & 14.377 & 14.706 & 4.0\% \\
3: + count linear in resources & 109.8 & 1546.6 & 14.081 & 15.414 & 4.9\% \\
\bottomrule
\end{tabular}
\end{table*}

Two findings emerge.

\paragraph{Finding 1: the profit bug is load-bearing.}
Correcting the profit formula from $\text{price} - 0.2\sqrt{1/s}$ to the
intended $\text{price} - \sqrt{s}$ (rung~1) collapses the surviving
population from approximately~147~firms to approximately~2.  The full row
set at rung~1 is: reg=0.25 $\to$ 4.1~firms; reg=0.5 $\to$ 2.0~firms;
reg=0.75 $\to$ 11.8~firms.  The mechanism is clear: under the archived
formula, $\sqrt{1/s}$ diverges as share $\to 0$, making small-share firms
catastrophically unprofitable.  Mass culling freed market-share capacity,
which sustained the entry gate ($\text{share}/\text{resources} < 0.98$),
which in turn sustained the population.  The defect was not incidental; it
was the engine of the qualitative dynamics.

\paragraph{Finding 2: the headcount identity is structural.}
GDP per firm stays within 4.0--6.3\% across \emph{all four} rungs, while
aggregate GDP swings from 19.5 to 1546.6 (a range of 58--161\% around
the center rung).  The proportionality of GDP to firm count is not caused by
any single defect; it is an architectural property of the model: each firm's
contribution to GDP is approximately its price, prices are drawn from and
attracted to a narrow band around~15, and the only substantial between-cell
variance comes from how many firms survive.

\medskip
\noindent\textit{Caveat:} the rung-2 asymmetry (a log-share-dependent
1.5/0.5 weighting between raise-ten and lower-ten) is our illustrative
construction, not a correction.  The original report documents an asymmetry
that the code never implemented (Defect~B), and we must choose
\emph{some} distinct pair to continue the ladder; this particular
construction is one of many that could serve.

\subsection{The Price Anchor}\label{sec:anchor}

The constant~$15$ appears in both the initialization mean
(\texttt{INIT\_PRICE\_AVG}, L70/L103) and the share-update rule (L160,
literal~$15$).  To disentangle these roles, we test three variants under
bounded profit (rung~1 conditions), 15~seeds, 50~turns
(Table~\ref{tab:anchor}).

\begin{table*}[t]
\centering
\caption{Price-anchor variants (15~seeds, 50~turns, bounded profit).}\label{tab:anchor}
\begin{tabular}{lccc}
\toprule
Variant & Med.\ price & Firms & GDP/firm \\
\midrule
Init 15, anchor 15 (original) & 11.639 & 2.2 & 9.589 \\
Init 25, anchor 15 (broken)   & 16.058 & 103.4 & 15.268 \\
Init 25, anchor 25 (both parameterized) & 18.625 & 1.0 & 17.625 \\
\bottomrule
\end{tabular}
\end{table*}

Three observations.  First, fixing \emph{both} hardcoded-15 sites (the
``both parameterized'' variant) still does not yield a working model: the
population collapses to approximately~1~firm.  Second, shifting the
initialization mean alone (``init~25, anchor~15'') creates a large
population because firms initialized far above 15 are driven toward it by
the share rule, and this contraction somehow interacts with the entry gate to
sustain many firms. But this is an artifactual interaction, not a designed
mechanism.  Third, in the unmodified (archived) model, shifting the
initialization mean to 25 or 50 while leaving the anchor at 15 causes
complete extinction by turn~100 (verified separately), because all prices
start above the attractor and the share multiplier
$(1 - (p-15)^3/150)$ becomes negative for $p > 15 + \sqrt[3]{150} \approx
20.3$, zeroing out shares.  The constant is welded into both initialization
and the state-update rule; removing it from one site without the other
produces extinction.

\subsection{Adjudication of Contradictory Claims}\label{sec:adjudication}

Model~II's original report contains an internal contradiction.  On p.~177,
the discussion states ``regulation appears most important'' for simulated
development.  On p.~223, the conclusion reverses: ``resources has the
greatest impact on development.''  Our sweep evidence (Table~\ref{tab:effects})
is unambiguous: p.~177 was correct.  Regulation is the only parameter that
moves GDP at all, with an effect size of 2.27--5.19~pooled standard
deviations; resources reaches at most 0.74~sd.  The p.~223 claim is
Model~I's conclusion---where resources controlled $n$ linearly---carried
forward into a model where the firm-count formula multiplies
$(\text{res} - 0.5)$ by regulation, making resources inert when regulation
is small.  The author evidently recycled the earlier conclusion without
re-checking it against the new model's parameter space, illustrating a
failure mode distinct from coding errors: correct conclusions propagated into
a model that no longer supports them.

\section{Proposed Diagnostics}\label{sec:diagnostics}

The defects catalogued in this paper share a common trait: none would be
caught by the standard verification advice given in the ABM methods
literature (validation against empirical data, sensitivity analysis, code
review, and even independent reimplementation).  This section proposes seven
cheap, generic diagnostics and explains why the standard advice fails.

\subsection{Why Standard Advice Fails}\label{sec:standardfails}

The canonical prescription for ABM quality assurance is threefold: (i)~validate
against empirical data, (ii)~perform sensitivity analysis, and (iii)~have
the code reviewed or reimplemented by an independent party
\cite{Grimm2005,Wilensky2015}.  All three fail on silently degenerate models.

\emph{Validation} requires an empirical benchmark.  These models have none;
the parameters are unitless scalars on $[0,1]$ with no calibration.  But even
if a benchmark existed, the output is plausible: GDP values in the hundreds to
thousands, prices near 15, firms surviving and dying---nothing triggers a
``that cannot be right'' reaction.  A model that produces the right number for
the wrong reason passes validation.

\emph{Sensitivity analysis} reports which parameters matter and which do not.
In Model~I the weight-table collapse makes the semi-cooperative probability
identically $1/3$; a sweep over the design space correctly reports
insensitivity to all three parameters, but does not reveal \emph{why}.  The
analyst concludes the model is robust when it is in fact degenerate.  In
Model~II, the \texttt{1~**~regulation} defect removes regulation's effect on
action selection, but regulation still enters the firm-count formula, so a
sweep reports regulation as important (correctly) without ever flagging that
its channel of influence is not the one the modeler intended.

\emph{Reimplementation} was tested directly.  An independent from-specification
reconstruction silently corrected two defects by writing clean code
(parameterizing the hardcoded~15, omitting the regulation multiplier in the
firm-count formula) and consequently reached incorrect conclusions that the
price attractor tracks initialization and that resources dominates GDP.  Good
engineering practice destroyed the evidence that a verifier needs.

\subsection{Diagnostic 1: Null-Dynamics Baseline}\label{sec:diag-null}

\paragraph{What it is.}
Run the model with dynamics disabled (zero simulation turns) and compute the
expected value of the output variable from the initialization distribution
alone.  Compare this to the reported dynamic result.

\paragraph{What it catches.}
Any model whose output is dominated by initialization rather than dynamics.
If the null-dynamics prediction matches the simulated output, the simulation
turns contribute nothing of substance.

\paragraph{Cost.}
One additional function evaluation (or, for analytic initializations, a closed-form
calculation).  For Model~I, the null-dynamics expectation is
$E[\text{GDP}] = n \times \mu_{\text{clip}} = n \times 15.0677$, which matches
the 100-run simulation mean to within 0.07\%.  A single line of arithmetic
kills the headline result.

\paragraph{What it would have caught here.}
The entire Model~I finding: GDP is not a dynamic equilibrium but a direct
readout of the initialization.  For Model~II, the null-dynamics value
($100 \times 15.0677 = 1506.8$ for the center cell) deviates from the
simulated value (1401.9), so the baseline does not kill the result
outright. Yet, the \emph{direction} of departure (GDP lower than the
null-dynamics prediction despite entry adding firms) signals that culling,
not dynamics, shapes the outcome.

\medskip
\noindent This is the paper's primary methodological recommendation.  It costs
nothing and catches the most damaging failure class: models that report
dynamics but deliver statics.

\subsection{Diagnostic 2: Derived-Parameter Dump}\label{sec:diag-dump}

\paragraph{What it is.}
Before any simulation run, compute and print the full derived action-probability
table for every design cell.  Do not bury derived quantities inside the
simulation loop; make them visible.

\paragraph{What it catches.}
Parameter-space collapse: cases where nominally distinct design cells share
identical transition kernels, or where a parameter enters the formula as a
no-op.

\paragraph{Cost.}
A print statement executed once per cell.

\paragraph{What it would have caught here.}
In Model~I: the weight-table collapse ($p_{\text{semi}} \equiv 1/3$ in all
eight cells).  In Model~II: the \texttt{1~**~regulation} identity (the
non-cooperative score contains the constant~$0.5$ regardless of regulation),
and the character-for-character identity of \texttt{lowerTen} and
\texttt{raiseTen} (both actions always have equal probability).

\subsection{Diagnostic 3: Design-Cell Distinctness Check}\label{sec:diag-hash}

\paragraph{What it is.}
Hash the full vector of derived kernel parameters for each design cell;
assert that the number of unique hashes equals the number of cells.

\paragraph{What it catches.}
Aliased cells: distinct parameter combinations that produce identical
simulation kernels.

\paragraph{Cost.}
Negligible (one hash per cell, one set-membership check).

\paragraph{What it would have caught here.}
Model~I's $2^3 = 8$ factorial design has only 7~distinct
$(n, p_{\text{non}})$ pairs: cells $(0,1,0)$ and $(1,0,1)$ share
$p_{\text{non}} = 1/3$ (though they differ in $n$, so the aliasing is partial
and limited to per-firm statistics).  A hash over the full vector including $n$
would not fire; a hash over the transition kernel alone would.  This
diagnostic is most valuable when the full design collapses to far fewer
distinct points than intended.

\subsection{Diagnostic 4: Dispersion Logging}\label{sec:diag-dispersion}

\paragraph{What it is.}
At every simulation turn, log the cross-sectional standard deviation of each
state variable (price, profit, market share).

\paragraph{What it catches.}
Consensus collapse (dispersion $\to 0$ within a few turns) and pinned
attractors (dispersion converges to a value determined by a hardcoded
constant rather than by the interaction of agents).

\paragraph{Cost.}
One variance computation per turn, and thus negligible relative to the agent update
loop.

\paragraph{What it would have caught here.}
Model~I: price standard deviation falls from 2.6 to below $10^{-6}$ within
two turns (half-life 0.5--1.3~turns depending on cell), demonstrating
that the dynamics achieve nothing but averaging initialization noise to
consensus.  Model~II: dispersion stabilizes at 0.14--0.36, which does not
itself signal an error, but tracking the level over time would reveal that it
is determined entirely by the $\pm 10\%$ raise/lower actions and the
contraction rate of the share formula, not by any parameter the modeler
varies.

\subsection{Diagnostic 5: Export Assertions}\label{sec:diag-export}

\paragraph{What it is.}
Before writing any row to the output dataframe or CSV, assert basic
invariants: values are finite, within plausible range, and represent the
\emph{post-removal} state (i.e., no firm that will be removed this turn
appears in the export).

\paragraph{What it catches.}
Record-before-removal errors: firms that are logged then immediately deleted,
contaminating the exported data with zombie rows.

\paragraph{Cost.}
One assertion per export row.

\paragraph{What it would have caught here.}
Model~II Defect~D: line~167 appends each firm's export row \emph{before} the
removal filter at lines~173--174.  Consequently, 1.7\% of exported rows
(104/6069 in one 40-turn baseline run) represent firms that were removed in
the same turn they were recorded (i.e., firms with profit values below $-10^6$).
Any downstream analysis (e.g., fitting a distribution to profits) inherits
this contamination.  A simple assertion
$\texttt{profit} > -10^4$ on export would have flagged the defect
immediately.

\subsection{Diagnostic 6: Repeated-Constant Scan}\label{sec:diag-constant}

\paragraph{What it is.}
Scan the source code for any numeric literal that appears in \emph{both} an
initialization statement and a state-update rule.  Flag it as a
coupled magic number: a single value that pins the initialization to the
dynamics, creating an untested co-dependency.

\paragraph{What it catches.}
Hardcoded attractors: constants that simultaneously set the initial condition
and define the equilibrium, making it impossible to test whether the model's
dynamics produce the equilibrium or merely start there.

\paragraph{Cost.}
A single grep-level pass over the source (implementable as a linter rule or
pre-commit hook).

\paragraph{What it would have caught here.}
The constant~$15$ in Model~II appears in the initialization mean
(\texttt{INIT\_PRICE\_AVG}, L70/L103) and in the share-update rule (L160,
literal~$15$).  Because prices are initialized near~15 and the share
multiplier has its unique fixed point at price~$=~15$, prices can never leave
the neighborhood of~15 regardless of what the dynamics ``want.''  The coupled
constant is the mechanism of the attractor, not a coincidence, and would be
caught by a two-line grep.

\subsection{Diagnostic 7: Ablation as Verification}\label{sec:diag-ablation}

\paragraph{What it is.}
For each suspected defect, toggle it (repair one defect at a time) and check
whether the model's qualitative findings survive.  If a repair causes
qualitative collapse (e.g., from 147~firms to 2), the original finding
depends on the defect and is not a property of the intended model.

\paragraph{What it catches.}
Load-bearing defects: coding errors whose presence is required for the model
to produce its reported behavior.  No single-run diagnostic can detect these,
because the defect-laden model runs without error and produces plausible
output.

\paragraph{Cost.}
One additional sweep per suspected defect. This is more expensive than the other
diagnostics, but far cheaper than a full reimplementation, and the only
diagnostic that can distinguish a cosmetic bug from a structural one.

\paragraph{What it would have caught here.}
The profit-formula defect (Defect~C): correcting $\sqrt{1/s}$ to $\sqrt{s}$
collapses the population from $\sim$147 to $\sim$2~firms, demonstrating that
the model's qualitative behavior (a self-sustaining population of many firms)
depends on the defect.  No amount of validation, sensitivity analysis, or
code review would reveal this, because the \emph{defective} model is the one
that produces plausible output.  Ablation inverts the question: instead of
asking ``does the code match the specification,'' it asks ``does the finding
survive the fix?''

\subsection{Summary and Recommendation Hierarchy}\label{sec:diag-summary}

Table~\ref{tab:diagnostics} summarizes the seven diagnostics by cost and
detection scope.

\begin{table*}[t]
\centering
\caption{Diagnostic checklist.}\label{tab:diagnostics}
\begin{tabular}{clll}
\toprule
\# & Diagnostic & Cost & Catches \\
\midrule
1 & Null-dynamics baseline & 1 evaluation & Initialization dominance \\
2 & Derived-parameter dump & 1 print/cell & Parameter collapse \\
3 & Design-cell hash & Negligible & Aliased cells \\
4 & Dispersion logging & 1 sd/turn & Consensus collapse \\
5 & Export assertions & 1 assert/row & Zombie-row contamination \\
6 & Repeated-constant scan & 1 grep & Hardcoded attractors \\
7 & Ablation toggle & 1 sweep/defect & Load-bearing defects \\
\bottomrule
\end{tabular}
\end{table*}

\begin{table}[htbp]
\centering
\caption{Coverage of the six catalogued failures by the proposed diagnostics.
A check mark means that the diagnostic directly exposes the failure mechanism
or its immediate invariant violation.}\label{tab:defect-diagnostic-map}
\small
\begin{tabular}{p{0.34\linewidth}ccccccc}
\toprule
Failure & 1 & 2 & 3 & 4 & 5 & 6 & 7 \\
\midrule
Model I: initialization/headcount dominance & $\checkmark$ &  &  & $\checkmark$ &  &  &  \\
Model I: strategy-weight collapse &  & $\checkmark$ & $\checkmark$ &  &  &  &  \\
Model II A: regulation score no-op &  & $\checkmark$ &  &  &  &  &  \\
Model II B: identical raise/lower scores &  & $\checkmark$ &  &  &  &  &  \\
Model II C: inverse-share profit term &  &  &  & $\checkmark$ &  &  & $\checkmark$ \\
Model II D: export-before-removal order &  &  &  &  & $\checkmark$ &  &  \\
\bottomrule
\end{tabular}
\end{table}

The repeated-constant scan (Diagnostic~6) additionally exposes the hardcoded
price-anchor coupling discussed in Section~\ref{sec:model2}.  We treat that
coupling as a structural verification hazard rather than one of the six
catalogued code defects, so it is not needed to make the six-defect coverage
claim in Table~\ref{tab:defect-diagnostic-map}.

We recommend diagnostics~1--6 as low-cost pre-release checks for agent-based
models, particularly when aggregate outputs lack a strong external oracle.  They are generic (applicable to any ABM regardless of
domain), cheap (none requires more than one additional simulation run), and
together they cover the five defect classes documented in this paper:
initialization dominance, parameter collapse, consensus collapse,
record-order errors, and coupled constants.  Diagnostic~7 (ablation) is
more expensive and requires a hypothesis about which code paths may be
defective, but it is the only method that can detect load-bearing defects---the
class that makes plausible output \emph{evidence against} correctness.

\section{Discussion and Conclusion}\label{sec:discussion}

\subsection{The anatomy of silent degeneracy}

The six defects catalogued in this paper span every phase of the simulation
pipeline: initialization (the hardcoded price anchor), action selection (the
collapsed weight table, the identical raise/lower scores, the constant
exponentiation), state update (the inverted profit formula), and export (the
pre-filter row append).  No single phase is privileged.  What unites the
instances is not their location but their phenotype: each produces output
that is numerically plausible, internally consistent across runs, and
indistinguishable from a working model by any statistic the original reports
computed.

This phenotype is what makes the failure class dangerous.  A crash is
self-announcing.  A numerical overflow triggers an exception.  An obviously
wrong result (e.g., negative prices, GDP of zero) invites inspection.  Silent
degeneracy does none of these.  Model~I reports GDP means of 1357.27 and
1657.67 with standard deviations in the range 27--36, across eight design
cells with apparent parametric sensitivity.  These numbers are arithmetically
correct: they match the analytic prediction $n \times 15.0677$ to within
0.07\%.  The problem is that this prediction requires \emph{zero turns of
simulation}: it is the expected value of the initialization distribution
summed over firms.  The model's dynamics contribute nothing beyond additional
variance.

Model~II is more instructive because it was written with awareness that
Model~I's design might be degenerate.  The repair introduced five actions
instead of three, continuous parameters, firm entry and exit, and a
market-share state variable.  Yet the artifact survived in disguised form:
GDP remained proportional to firm count, with GDP per firm spanning only
8.6--9.7 (a 6\% band) while GDP itself ranged from 1138 to 1983 (a 74\%
band).  The repair changed which parameter controlled the count (resources
in Model~I, regulation in Model~II) but preserved the structural identity.
Neither report noticed this substitution.

\subsection{Why aggregate review can fail}

The defects are difficult to identify from aggregate results because the
reported statistics are numerically coherent with the implemented code.
Model~I's headline means are predicted almost exactly by initialization and
firm count alone, while Model~II retains plausible price distributions despite
several incorrect expressions.  Review at the level of prose descriptions and
summary tables can therefore miss the decisive implementation detail.  This is
consistent with the broader ABM verification literature, which recommends
source-level testing, replication, and multiple complementary checks rather
than treating plausible macro-output as a verification oracle.

\subsection{The reimplementation hazard}

Perhaps the most transferable finding is that good engineering practice can
actively destroy the evidence a verifier needs.  During the forensic
investigation, three separate analysis attempts of Model~II began from
different source materials and each initially reached a different incorrect
characterization:

\begin{enumerate}
\item An analytic reading of the formulas that initially missed the
  $\texttt{regulation}$ multiplier in the firm-count expression.
\item A from-specification reconstruction written from the report and
  planning notes.  This reconstruction, by writing clean code, silently
  removed two defects: it parameterized the share-update anchor (where the
  original hardcodes \texttt{15}) and omitted the
  $\times\,\texttt{regulation}$ factor from the firm-count formula.  It then
  reported ``attractor tracks initialization, artifact confirmed'' (its
  perturbation test succeeded because the anchor coupling was gone) and
  ``resources dominates via firm count'' (because the regulation gate was
  gone).  Both conclusions are wrong for the actual code.
\item A first-pass direct code reading that correctly identified several
  defects but initially mischaracterized their interactions.
\end{enumerate}

These were not blinded replications or independent analysts, and we do not
present them as such.  They are documented failure modes encountered during a
single forensic project.  The reconstruction is the most instructive case: a competent implementer, faithfully following a
specification, normalized away load-bearing bugs by applying standard
programming practice (parameterizing constants, omitting dead terms).  The
resulting code was cleaner, more readable, and \emph{more wrong} in its
conclusions about the original model than a literal transcription would have
been.

This has a direct methodological implication.  Replication studies that
reimplement from a published description (the standard recommended by
replication protocols in the agent-based modeling literature) are vulnerable
to exactly this failure.  A replication that ``succeeds'' (produces similar
output) may do so because it has independently constructed the same
artifact.  A replication that ``fails'' (produces different output) may have
inadvertently fixed a bug.  Neither outcome is interpretable without access
to the original source code.

\subsection{The ablation result}

The four-rung ablation ladder demonstrates that in a model sustained by
compensating defects, a locally correct repair can expose failures that were
previously masked.  Fixing the profit formula alone (Rung~1) collapses the
population from approximately~147~firms to approximately~2.  The repair is
correct with respect to the documented intended formula; the collapse occurs
because the erroneous inverse-share term had supplied culling pressure that
freed capacity for entry.  Removing that pressure leaves the remaining entry,
removal, and action mechanisms uncompensated.  Adding a reconstructed raise/lower asymmetry (Rung~2)
recovers a 61-firm population.  Making the firm count linear in resources
rather than gated by regulation (Rung~3) reaches 110~firms.  At every rung,
GDP per firm remains within a 4--6\% band: the headcount identity is
structural, not caused by any single defect.

The implication is that ``fix the bug'' is not a meaningful instruction for
this model.  The defects are not independent; they form a coupled system in
which each compensates for the others.  Removing one exposes the damage done
by those that remain.  This is not an exotic pathology: any model with
multiple interacting state-update rules, calibrated (implicitly or
explicitly) to produce reasonable output, is susceptible.  If calibration
occurred \emph{in the presence of} a defect, the calibrated parameters
encode compensation for that defect, and repairing it invalidates the
calibration.

\subsection{What a corrected model would require}

A natural referee question is: why not simply fix the bugs and report the
corrected results?  We address this directly.  A corrected model would
require (a)~respecification of the profit function to achieve the intended
economies of scale without the divergent-cost pathology; (b)~recalibration of
the entry gate, removal threshold, and score functions to sustain a
non-trivial population under the corrected dynamics; (c)~resolution of the
anchor coupling (parameterizing the literal~\texttt{15} in the share-update
rule); and (d)~validation against at least qualitative empirical targets,
which neither version ever possessed.  This is a model-building exercise,
not a debugging exercise, and it would not inherit any validity from the
present results.  We therefore decline to present one and instead contribute
the diagnostic methodology for preventing the class.

One methodological note bears on the paper's own reflexive standard.  An
early stage of this analysis relied on a re-transcription of Model~II rather
than the original source, and a separate from-specification reconstruction
was also produced.  Both silently normalized away defects (e.g., parameterizing a
hard-coded constant, dropping a multiplier) and both consequently yielded
incorrect conclusions.  The results reported here therefore come from
executing the archived original itself, checksum-verified, on the principle
that a verification claim about a program must be evidenced by running
\emph{that} program.

\subsection{Diagnostic sufficiency}

Section~\ref{sec:diagnostics} proposes seven checks: six low-cost
pre-release diagnostics and a more targeted ablation test.  It is worth
emphasizing how cheap the first six are.  The null-dynamics baseline for Model~I is a
single multiplication: $90 \times 15.0677 = 1356.09$ versus the reported
1357.27, a 0.07\% discrepancy that should alarm any modeler whose
simulation runs 20~turns and claims parametric effects.  Dumping the
action-probability table is a print statement inserted before the simulation
loop.  Logging cross-sectional price dispersion per turn is one line of
code.  Asserting on exported rows (no removed firms in output) is a
filter predicate.  Grepping for a magic constant is a shell command.  None
requires knowing the ``right'' answer.  All require only that the modeler
ask: ``is there something this model could be doing that my summary
statistics would not reveal?''

The cost of not asking is illustrated by the specimen: two generations of model development and confident numerical conclusions, all
of which reduce to an artifact of firm count.

\subsection{Limitations}

This paper studies exactly two closely related models with overlapping
authorship and shared design ancestry.  We do not
claim that silent degeneracy is prevalent in the published ABM literature,
nor that our diagnostic checklist is complete.  The specimen's value lies in
its completeness of access, not its representativeness.

The ablation ladder's Rung~2 uses a reconstructed raise/lower asymmetry
(log-share-dependent 1.5/0.5 weighting) that is our construction, since
the original report documents an asymmetry the code never implemented.  It
should be read as an illustrative reconstruction, not a correction.

We also note that the price-convergence analysis for Model~I uses the term
``exchangeability'' for the sequential in-place update process.  The sum
process $S_T = \sum_i f_i(T)$ satisfies $\mathbb{E}[S_T] =
\mathbb{E}[S_0]$ by exchangeability of the i.i.d.\ initialization, not by
any martingale property of the per-step dynamics (the conditional drift is
generically nonzero).

\subsection{Conclusion}

Silent degeneracy is not a synonym for ``bug.''  It is a bug plus a
phenotype: the output that results is plausible, consistent, and resistant
to detection by the standard tools of code review, statistical summary, and
even reimplementation.  We have shown that a compact diagnostic suite---including a
null-dynamics baseline, derived-parameter checks, dispersion tracking, export
assertions, constant-coupling detection, and targeted ablation---exposes the
instances we catalogue; Table~\ref{tab:defect-diagnostic-map} states that
coverage explicitly.  We have shown that partial repair of compensating defects
makes output worse, not better.  And we have shown that reimplementation
from specification can normalize away load-bearing bugs, producing
conclusions that are confident, well-coded, and wrong.

The methodological recommendation is simple: before believing a simulation's
output, verify that the output requires the simulation.  If
$\mathbb{E}[\text{GDP}]$ at $T{=}0$ already matches the reported result,
the model's dynamics are not earning their keep.

\section*{Acknowledgements}

The first-generation model analyzed in Section~\ref{sec:model1} was developed
jointly with Luke Chakonis and Julia Schwasnick, who reviewed this manuscript
and consented to the reuse and analysis of the shared code.  The forensic
analysis and conclusions presented here are the present author's.

\bibliographystyle{plainnat}
\bibliography{refs}

\end{document}